# Stabilizing quasi-hexagonal structure of an elemental ferromagnet via kagome antiferromagnetic superlattices

Xiaoyue Song[a,b,1], Qiyuan Feng[c,1], Lantao Liu[a,d,1], Tongao Sun[a], Jiajie Duan[a,e], Yongcheng Deng[a], Tianxiao Nie[b], Weibin Cui[d,*], Qingyou Lu[c,*], Guodong Wei[b,*], Xionghua Liu[a,e,*], and Kaiyou Wang[a,e,*]

[a] State Key Laboratory of Semiconductor Physics and Chip Technologies, Institute of Semiconductors, Chinese Academy of Sciences, Beijing 100083, China

[b] School of Integrated Circuit Science and Engineering, Fert Beijing Institute, Beihang University, Beijing 100191, China

[c] Anhui Province Key Laboratory of Low-Energy Quantum Materials and Devices, HFIPS, High Magnetic Field Laboratory, Chinese Academy of Sciences, Hefei 230031, China

[d] Key Laboratory of Electromagnetic Processing of Materials Ministry of Education, Northeastern University, Shenyang 110819, China

[e] College of Materials Science and Optoelectronics Engineering, University of Chinese Academy of Sciences, Beijing 100049, China

[1] These authors contributed equally to this work.

Email addresses: cuiweibin@epm.neu.edu.cn; qxl@ustc.edu.cn; jellwei@buaa.edu.cn; xionghualiu@semi.ac.cn; kywang@semi.ac.cn

**Hexagonal materials have emerged as a promising frontier in materials science featuring unique fundamental physics and transformative application potential. Iron (Fe), one of the universe’s most abundant and stable elements, underpins the steel industry, the hexagonal Fe is pivotal to geophysics, yet its magnetic structure and physical properties remain incompletely elucidated. Here, we achieved the stabilization of quasi-hexagonal Fe structure by leveraging kagome antiferromagnetic FeSn in Fe/FeSn superlattices, driven by favorable lattice matching and robust interfacial exchange coupling between FeSn and Fe layers. The superlattices exhibit a ferromagnetic properties with a well-defined periodicity of $60^{o}$ for their in-plane magnetic easy axes. The out-of-plane magnetic reversal characteristics were revealed via magnetic force microscopy and high-field temperature-dependent transport measurements. Beyond deepening insights into the physical properties of hexagonal Fe structure, our work offers a robust strategy to stabilize quasi-hexagonal structures in non-hexagonal materials and probe their corresponding physical properties,**

**which in turn opens new avenues for exploring emergent phenomena in kagome systems.**

# 1. Introduction

Hexagonal materials, consisting of layers stacked in a hexagonal lattice with atoms located at the vertices of each hexagon, have become a highly attractive research direction in the field of materials science in recent decades [1-4]. Hexagonal insulators, semiconductors, and metals have been widely applied in magnetic recording and data storage [5], high-efficiency power electronic devices [6], nuclear reactor fuel cladding [7], the aerospace and aviation industries [8], and lightweight enclosures for computer, communication, and consumer electronics (3C) products [9]. As one of the most abundant and stable elements in the universe, iron (Fe) serves as the cornerstone of the steel industry, its physical properties are critical to numerous scientific fields. Besides its conventional body-centered cubic (bcc) $\alpha$-phase, Fe exhibits a face-centered cubic (fcc) $\gamma$-phase at temperatures above 1186 K, or a hexagonal close-packed $\varepsilon$-phase under high pressure [10]. The hexagonal Fe plays a central role in geophysics: the Earth’s inner core is believed to be primarily composed of this phase [11], yet its magnetic structure and corresponding physical properties have been a subject of scientific debate for several decades, which leads to contradictory results from experiments and theory [12-19].

To overcome the high pressure required for hexagonal Fe formation, numerous studies have endeavored to fabricate hexagonal Fe via multilayer thin films format using molecular beam epitaxy (MBE) or magnetron sputtering. Yet, its claimed magnetic ground state remains highly controversial, with conflicting reports of nonmagnetic, antiferromagnetic, ferromagnetic accompanying with complex mixture magnetic structures in the literatures [20-26]; in particular, the $60^{o}$ periodicity of magnetic easy axes, a key fingerprint of hexagonal Fe thin films, has yet to be observed experimentally. Thus, selecting an appropriate template material to stabilize the hexagonal structure and comprehensively elucidate its magnetic properties is urgently required. Defined as a two-dimensional lattice composed of corner-sharing triangles that further assemble into a periodic array of hexagons and triangles, the kagome lattice inherently hosts Dirac fermions, flat bands, and van Hove singularities within its electronic structure [27-29], which has become a fruitful playground for investigating the quantum interactions among geometry, topology, spin, and correlation in condensed matter physics [30-37].

Here, we stabilize quasi-hexagonal Fe by constructing Fe/FeSn superlattices with kagome antiferromagnetic FeSn, leveraging favorable lattice matching and strong interfacial exchange coupling between the Fe and FeSn layers. Our findings not only advance the fundamental understanding of quasi-hexagonal Fe’s physical properties, but also establish a versatile approach to stabilize quasi-hexagonal structures in non-hexagonal materials, which in turn facilitates the exploration of novel phenomena in kagome-based systems.

## 2. Materials and methods

### *2.1.* ***Sample preparation***

The Fe/FeSn thin films were grown by MBE in an ultrahigh vacuum (UHV) chamber with a base pressure in the $5 \times 10^{-11}$ Torr range. High purity Fe metal and Sn metal were evaporated from LUXEL Radak effusion cells at temperatures of about $1290^{o}C$ and $990^{o}C$, respectively. The substrates were annealed for 1 h at $600^{o}C$ in an oxygen pressure of $1.2 \times 10^{-2}$ Torr to obtain a clean and well-ordered surface structure prior to the Fe and/or FeSn deposition. A 2.5 nm-thick Fe layer was deposited on $Al_2O_3$ (0001) substrates at $150^{o}C$ to serve as the buffer layer. Subsequently, alternating layers of FeSn and Fe thin films were grown at $260^{o}C$ to fabricate the target superlattice structures. The Fe and Sn deposition fluxes were calibrated using a quartz-crystal monitor (QCM) at the growth position prior to film deposition, with the fluxes set to 0.7 Å $min^{-1}$ and 1.1 Å $min^{-1}$ for Fe and Sn, respectively, to facilitate the growth of FeSn thin films. Finally, a 5 nm-thick Te thin film was deposited via MBE at room temperature to serve as a protective layer. To investigate the formation of quasi-hexagonal Fe thin films and characterize their magnetic and transport properties, we grew three Fe/FeSn superlattices: Fe (2.5 nm)/[FeSn (2 nm)/Fe (0.8 nm)]$_8$, Fe (2.5 nm)/[FeSn (1 nm)/Fe (0.8 nm)]$_8$, Fe (2.5 nm)/[FeSn (2 nm)/Fe (0.8 nm)]$_4$, as well as the reference samples consisting of Fe (2.5 nm)/FeSn ($t_{FeSn}$) heterostructures with $t_{FeSn}$ = 1 nm, 2 nm and 16 nm and pure Fe single layers with Fe thicknesses ($t_{Fe}$) of 4 nm and 8 nm for comparison.

## *2.2.* ***Thin films characterizations***

In situ and real-time monitoring of the epitaxial growth was performed by reflection high-energy electron diffraction (RHEED) measurement. X-ray diffraction (XRD) was employed for further ex situ investigation of the structural quality and the microstructure of the films. The surface topography and phase of the thin films were checked by atomic force microscopy (AFM). High-angle annular dark-field (HAADF)-scanning transmission electron microscopy (STEM) with energy-dispersive x-ray spectroscopy (EDS) was performed using a spherical aberration-corrected FEI Titan Cubed Themis 60-300 operated at 200 kV.

## *2.3.* ***Magnetic and magnetotransport measurements***

The magnetic measurements of our Fe/FeSn samples were carried out using a NanoMoke3 magneto-optical Kerr magnetometer. Then, the samples are patterned into Hall bar devices with channel widths of 10 μm by photolithography and Ar-ion etching. The low-field anomalous Hall effect and magnetotransport properties measurements were carried out at room temperature with a Keithley 2602 instrument as the source meter and a Keithley 2182 instrument as the nanovoltage meter. The high-field temperature-dependent transport measurements of Fe/FeSn samples were performed using a Physical Property Measurement System (PPMS).

### 2.4. ***Magnetic force microscopy***

A home-built variable temperature magnetic force microscopy (MFM) equipped with a 20 T commercial superconducting magnet (Oxford Instruments) was used. For the Fe/FeSn samples, since their magnetic easy axes are confined within the film plane, the interaction force between the local magnetic moments of Fe/FeSn and the MFM tip is relatively weak (attractive in nature), which gives rise to bright contrast (or dark contrast) in the MFM images.

## 3. Results

### 3.1. ***Microstructural characterizations***

Theoretical calculations have predicted complex magnetic behaviors in Fe monolayers grown on hexagonal transition metal surfaces, encompassing non-magnetism, antiferromagnetism, and ferromagnetism [17-19]. The experimentally reported quasi-hexagonal Fe thin films were typically fabricated via $[Fe/Ru]_n$ or $[Fe/Re]_n$ superlattices, as hexagonal Ru and hexagonal Re have lattice constants of a = 2.69 Å and a = 2.76 Å, respectively [24,25], which are close to the lattice constant of bcc-Fe (a = 2.87 Å) [10]. Owing to the inherent crystal structure discrepancy between hexagonal Ru (or hexagonal Re) and bcc-Fe, coupled with the substantial lattice mismatch at the interface with the corresponding Fe (111) plane, hexagonal Ru (or hexagonal Re) cannot serve as an ideal template for the epitaxial growth of hexagonal Fe thin films. Moreover, the Fe (110) thin film is prone to forming a like-hexagonal structure, with detailed analysis provided in Supplementary Fig. S1.

To obtain high-quality quasi-hexagonal Fe thin films and elucidate their intrinsic magnetic properties, we selected the $Al_2O_3$ (0001) substrate for the deposition of Fe (110) films as a buffer layer. Furthermore, we employed kagome antiferromagnetic FeSn to stabilize the metastable hexagonal phase via the fabrication of Fe/FeSn superlattices. (see Fig. 1(a)-(d)). The oxygen atoms on an O-terminated $Al_2O_3$ (0001) surface were reported to form an irregular hexagonal pattern with four sides length $s_1$

= 2.87 Å and two sides length $s_2$ = 2.53 Å (Fig. 1(b)) [38]. Fe atoms in the (110) plane have an irregular hexagonal pattern with four sides of length $s_1$ = 2.48 Å and two sides of length $s_2$ = 2.87 Å (see Fig. 1(c) and analysis in Supplementary Fig. S1(a)), while the kagome FeSn (0001) plane possesses a regular hexagon with sides of length s = 2.65 Å (Fig. 1(d) and Supplementary Fig. S1(b)) [39]. Thus, the fabrication of Fe/FeSn superlattices, aided by strong interfacial exchange coupling between the Fe and FeSn layers, offers a robust route toward the growth of high-quality quasi-hexagonal Fe thin films.

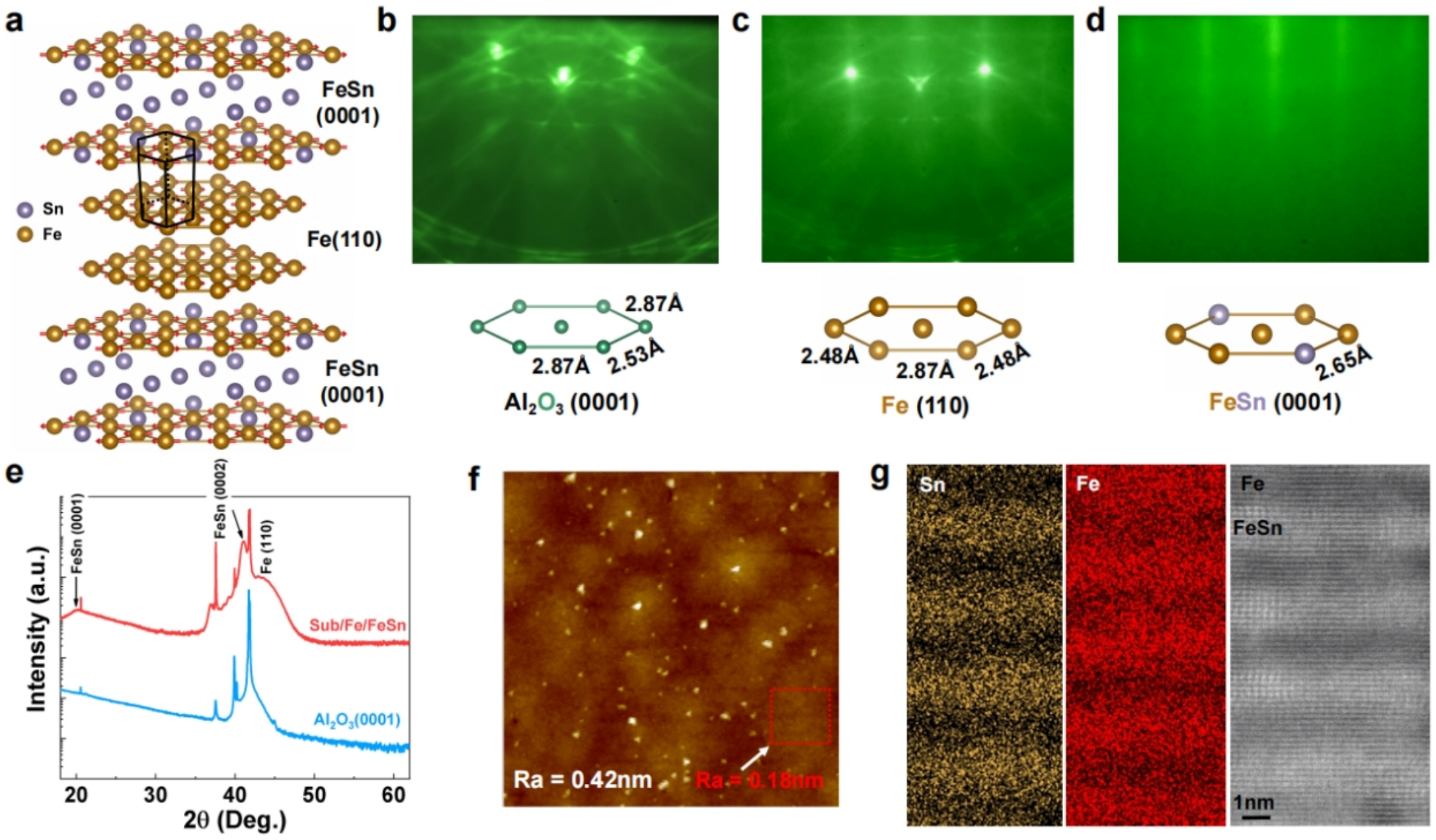

**Fig. 1.** Characterizations of the Fe/FeSn thin film. (a) Fe/FeSn spin/lattice structure. The hexagonal FeSn can stabilize the quasi-hexagonal Fe via Fe/FeSn superlattices (see the black lines). (b)-(d) RHEED patterns of substrate $Al_2O_3$ (0001) (b), Fe thin film (c) and FeSn thin film (d). The sharp RHEED streaks and the presence of Kikuchi lines suggest a flat and well-ordered single-crystalline surface structure of the thin film. The oxygen atoms on an O-terminated $Al_2O_3$ (0001) surface form an irregular hexagonal pattern with four sides length $s_1$ = 2.87 Å and two sides length $s_2$ = 2.53 Å (b); Fe (110) plane have an irregular hexagonal pattern with four sides of length $s_1$ = 2.48 Å and two sides of length $s_2$ = 2.87 Å (c); FeSn (0001) plane possesses a regular hexagon with sides of length s = 2.65 Å (d). (e) XRD pattern for Fe/FeSn thin film and blank substrate $Al_2O_3$ (0001), the film displays the FeSn (0001) and Fe (110) crystal orientation. (f) AFM images of a Fe/FeSn thin film, the average roughness of the entire film is ~ 0.42 nm, a localized area exhibits a roughness of ~

0.18 nm (the red square). (g) Cross-sectional STEM and EDS images of the of Fe/FeSn thin film.

The microstructural characterizations of our Fe/FeSn thin films were first conducted using *in situ* RHEED, the sharp RHEED streaks indicate a flat and well-ordered single-crystalline surface structure of the Fe and FeSn thin films (Fig. 1(c) and (d)) [40,41]. Moreover, the XRD patterns do not display any phase other than substrate, Fe (110) and FeSn (0002) (Fig. 1(e)). The surface morphology of the thin films was characterized using AFM. The average roughness of the entire film is ~ 0.42 nm, whereas localized areas (marked by the red square in Fig. 1(f)) show a reduced roughness of ~ 0.18 nm. The microstructure of our thin films was further characterized by cross-sectional STEM. Fig. 1(g) exhibits the STEM and EDS analyses to probe the interface in a representative Fe/FeSn superlattice thin film. The STEM image and EDS chemical map reveal the repetition of the Fe/FeSn superlattice structure along the growth direction. These characterizations confirm high quality of our Fe/FeSn thin films. Additional details regarding the experimental procedures, materials, and characterization methods can be found in the Methods Section.

## *3.2.* ***Magnetic properties***

We characterized the room-temperature magnetic properties of our Fe/FeSn samples via magneto-optical Kerr effect (MOKE) measurements as schematically illustrated in Fig. 2(a). Magnetization measurements reveal that only in-plane hysteresis loops ($M$ *vs.* $B$ curves) can be detected for both Fe/FeSn multilayers and Fe single-layer thin films (see Fig. 2(b) and Supplementary Fig. S2), indicating the magnetization easy axis lies within the film plane. To examine the in-plane magnetic anisotropy of our thin films, we measured the angular dependence of $M$ *vs.* $B$ curves, with the applied magnetic field rotated within the film plane. Fig. 2(c) presents the evolution of $M$ *vs.* $B$ curves for the $Fe(2.5\text{ nm})/[FeSn(2\text{ nm})/Fe(0.8\text{ nm})]_8$ sample, with the in-plane angle $\alpha$ varying from $10^o$ to $90^o$. Notably, analogous $M$ *vs.* $B$ curves is observable at an interval of 60 degrees, for instance, the hysteresis loops corresponding to $20^o$ and $80^o$, as well as $30^o$ and $90^o$.

We further performed hysteresis-loop measurements across a full $360^o$ angular range, and the resulting angular-dependent magnetization is summarized in Fig. 2(d). Evidently, the magnetization dependence on the angle shows a well-defined $60^o$ periodicity, which, to our knowledge, constitutes the first experimental report of this characteristic in Fe thin films. This result agrees well with the sixfold rotational symmetry of the kagome lattice in terms of its micromagnetic properties [42]. In sharp contrast, the Fe(2.5 nm) single-layer sample exhibits a $180^o$ periodicity (Fig. 2(e)). To quantitatively disentangle the contributions from the 2.5 nm-thick Fe buffer layer and the $[\text{FeSn(2 nm)/Fe(0.8 nm)}]_8$ superlattice, we fitted the angular-dependent MOKE signal (Fig. 2(d)) using the equation: $M(\phi) = A_6\cos(6\phi) + A_2\cos(2\phi) + A_0$, where $\text{A}_6$ and $\text{A}_2$ correspond to the sixfold and twofold components, respectively. The best-fit expression is $M(\phi) = -5.92\cos(6\phi - 4.24) - 3.82\cos(2\phi + 0.81) - 14.33$, which shows that the sixfold term $\text{A}_6$ dominates the angular dependence, while the twofold term $\text{A}_2$ serves as secondary modulation. The fitting curves for the sixfold and twofold components are presented in Supplementary Fig. S3. Furthermore, the $\text{Fe(2.5 nm)/}[\text{FeSn(1 nm)/Fe(0.8 nm)}]_8$ sample displays a weak irregular $60^o$ periodicity in its magnetization-angular curves (see Supplementary Fig. S4(a)), which suggests that the formation of a high-quality quasi-hexagonal Fe thin film is challenging when using a ultra-thin FeSn layer. For further comparison, we fabricated two sets of samples: Fe(2.5 nm)/FeSn($t_{\text{FeSn}}$) heterostructures with $t_{\text{FeSn}}$ = 1 nm, 2 nm and 16 nm and pure Fe single layers with Fe thicknesses ($t_{\text{Fe}}$) of 4 nm and 8 nm, and performed the *M vs. B* curves measurements over a full $360^o$ angular range, but no $60^o$ periodicity can be observed in their magnetization-angular curves (see Supplementary Fig. S4). These results demonstrate that interlayer interactions within the Fe/FeSn superlattice, mediated by the 2 nm-thick FeSn layers, induces and stabilizes the quasi-hexagonal Fe phase. While minor MOKE signal contributions from the Fe/FeSn interface cannot be fully ruled out.

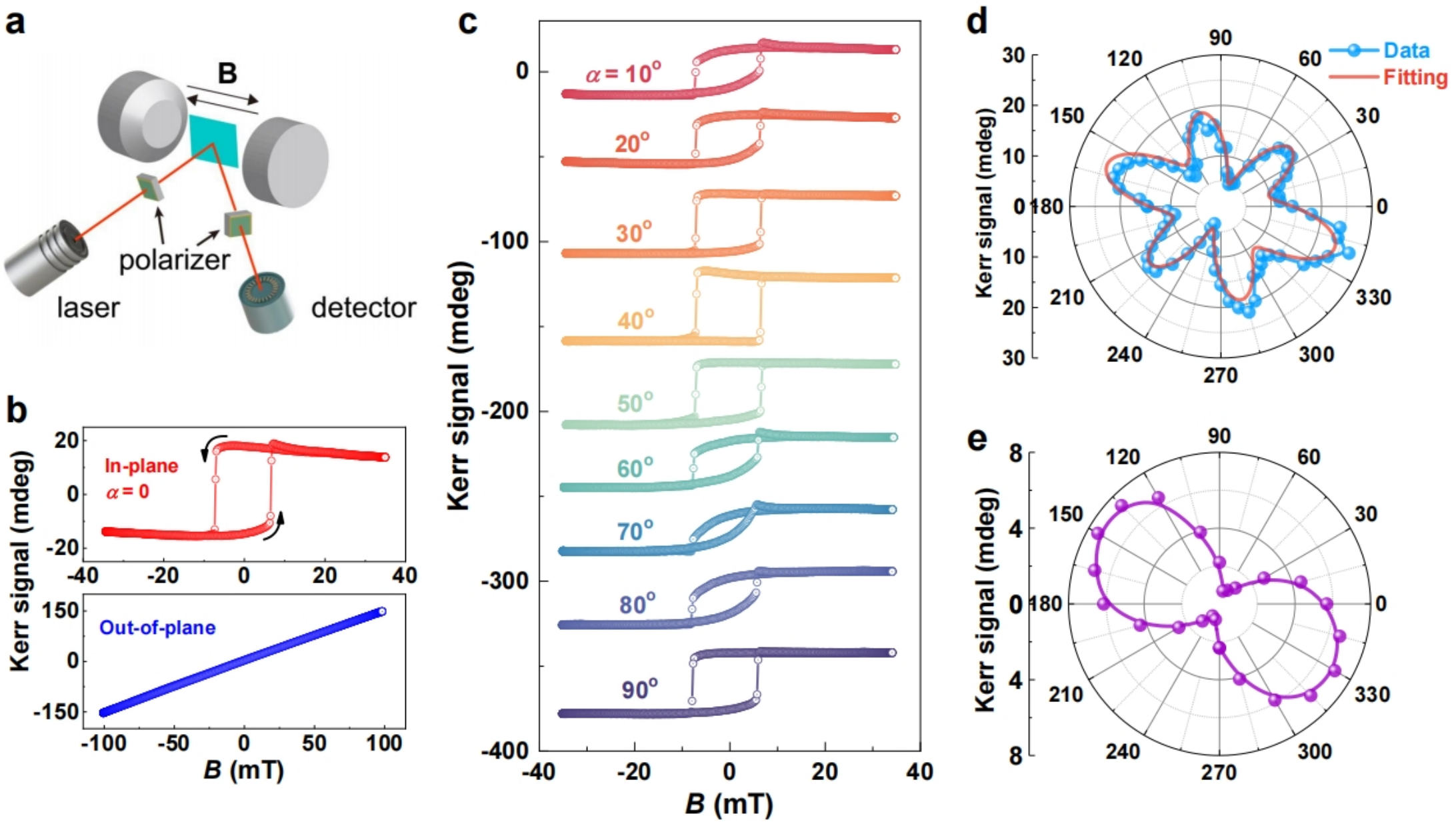

**Fig. 2.** Magnetic properties. (a) Schematic diagram of the MOKE measurement system. (b) Room-temperature $M$ vs. $B$ curves of the Fe(2.5 nm)/[FeSn(2 nm)/Fe(0.8 nm)]$_8$ sample measured at in-plane (up) and out-of-plane (down), respectively. The magnetization easy axis of the sample lies within the film plane. (c) Room-temperature $M$ vs. $B$ curves of the Fe(2.5 nm)/[FeSn(2 nm)/Fe(0.8 nm)]$_8$ sample measured with the in-plane angle $\alpha$ varying from $10^{\circ}$ to $90^{\circ}$. (d)-(e) Magnetization as a function of in-plane angle for the Fe(2.5 nm)/[FeSn(2 nm)/Fe(0.8 nm)]$_8$ (d) and Fe(2.5 nm) single-layer (e), respectively. The data in (d) exhibit a 60-degree periodicity, which can be well fitted using the equation: $M(\phi) = -5.92\cos(6\phi - 4.24) - 3.82\cos(2\phi + 0.81) - 14.33$. Whereas the Fe(2.5 nm) single-layer sample exhibits a $180^{\circ}$ periodicity in (e).

## *3.3. **Magnetotransport properties***

Since the magnetization easy axes of the samples are confined to the film plane, we prioritized the characterization of variations in their in-plane magnetotransport properties. Fig. 3 summarizes the dependence of magnetoresistance ($\mathrm{MR} = [\rho(B) - \rho(0)]/\rho(0) \times 100\%$) on the in-plane angle $\alpha$ for the Fe(2.5 nm)/[FeSn(2 nm)/Fe(0.8 nm)]$_8$ sample at room temperature. The MR *vs.* $B$ curves exhibit opposite behaviors at $\alpha = 0^{\circ}$ and $\alpha = 90^{\circ}$, as shown in Fig. 3(b) and (c), respectively. For a clearer presentation of how MR changes with the in-plane angle $\alpha$, we plotted one branch of the MR *vs.* $B$ curves (with $\alpha$ varying from $0°$ to $90°$) in Fig. 3(d). The MR peaks and their corresponding magnetic fields were defined as $MR_{max}$ (or $MR_{min}$) and $B_{max}$ (or $B_{min}$), respectively, as indicated by arrows in Fig. 3(d), these parameters are directly correlated with the reversal of Fe moments in Fe/FeSn multilayers. As $\alpha$ increases, the $MR_{max}$ ($\alpha = 0°$) gradually decreases and nearly vanishes at $\alpha = 60^o$, and $B_{max}$ shifts gradually from negative to positive values, as indicated by the dashed arrow in Fig. 3(d). Moreover, an $MR_{min}$ emerges at $\alpha = 30^o$ (see arrow marks) and reaches its extremum at $\alpha = 90^o$. The angular-dependent MR results also display a pronounced variation as the in-plane angle changes over $60^o$ intervals.

We subsequently measured the angular-dependent MR curves over a full $360^o$ angular range. Unlike the well-defined $60°$ periodicity in the magnetic properties (Fig. 2(d)), the MR behavior exhibits a more complex characteristic, as illustrated in Fig. 3(e) and Supplementary Fig. S5(a). The $dMR/d\alpha$ *vs.* $\alpha$ curve displays an overall $180^o$ periodicity (see the blue dashed line in Fig. 3(e)); yet it can be further decomposed into like-sub-periods at $60°$ intervals, which is analogous to the variation trend of angular-dependent $MR_{max}$ (or $MR_{min}$) and $B_{max}$ (or $B_{min}$) as shown in Fig. 3(f) and (g). When $\alpha$ increases from $0^o$ to $30^o$, $MR_{max}$ decreases sharply while $B_{max}$ varies slightly to an extreme value. With a further increase in $\alpha$ from $30^o$ to $60^o$, $MR_{max}$ presents a mild increase, whereas $B_{max}$ changes rapidly to attain a maximum of 3 mT. This distinct trend of variation can be regarded as an irregular $60°$ periodicity for both $MR_{max}$ and $B_{max}$. Similarly, the experimental data in Fig. 3(e) can be decomposed into sixfold and twofold contributions, with the best fitting expression $dM/d\alpha(\phi) = 0.00121\cos(6\phi + 0.9092) - 0.00305\cos(2\phi + 1.59471)$, see the dashed black line in Fig. 2(e). The extracted sixfold and twofold fitting components are plotted in Supplementary Fig. S6. The relatively large twofold component indicates a more complex magnetotransport response.

Accordingly, $MR_{min}$ and $B_{min}$ also display an irregular $60^o$ periodicity. Similar phenomena are observed for $MR_{max}$ and $B_{max}$ over the $\alpha$ ranges of $120^o$ - $240^o$ and $300^o$ - $360^o$, and for $MR_{min}$ and $B_{min}$ over the $\alpha$ ranges of $90^o$ - $120^o$ and $210^o$ - $330^o$, respectively (Fig. 3(f) and (g)). However, the MR *vs.* $\alpha$ curves for other samples, e.g., Fe (2.5 nm) single-layer film and Fe (2.5 nm)/FeSn (2 nm) heterostructure, exhibit only a $180^o$ periodicity (Supplementary Fig. S5(b) and (c)). Therefore, despite the greater complexity of the magnetotransport characteristics compared to the magnetic properties, roughly regular variations at 60° intervals were still noticed. These complex magnetotransport behaviors arise mainly from distinct magnetic anisotropies of the $[FeSn(2\ nm)/Fe(0.8\ nm)]_8$ superlattice (driven by strong interfacial exchange coupling) and the 2.5 nm-thick Fe single layer. A more detailed discussion can be found in Supplementary Fig. S5.

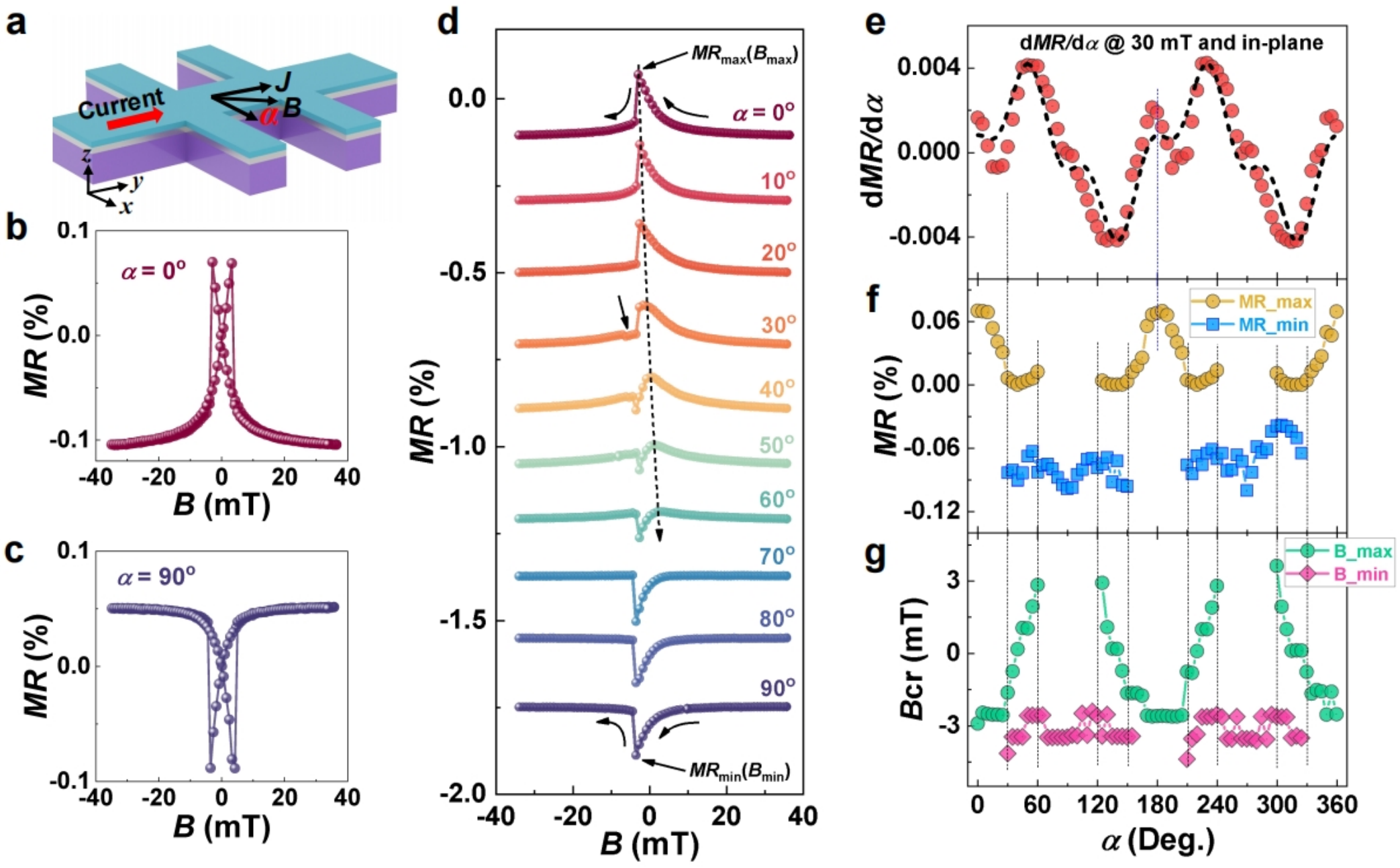

**Fig. 3.** In-plane magnetotransport properties. (a) Measurement schematic of the sample device. (b)-(c) Room-temperature MR *vs.* $B$ curves of the $Fe(2.5\ nm)/[FeSn(2\ nm)/Fe(0.8\ nm)]_8$ sample at in-plane angles of $\alpha = 0^o$ (b) and $\alpha = 90^o$ (c). It is observed that the curves exhibit opposite behaviors at these two angles. (d) Room-temperature MR *vs.* $B$ curves of the $Fe(2.5\ nm)/[FeSn(2\ nm)/Fe(0.8\ nm)]_8$ sample measured with $\alpha$ varying from $10^o$ to $90^o$. The MR peaks and their corresponding magnetic fields are defined as $MR_{max}$ (or $MR_{min}$) and $B_{max}$ (or $B_{min}$), respectively (as marked by the arrows). The variations of $MR_{max}$ (or $MR_{min}$) and $B_{max}$ (or $B_{min}$) with $\alpha$ can be observed. (e) In-plane angle $\alpha$ dependence of $dMR/d\alpha$ for $Fe(2.5\ nm)/[FeSn(2\ nm)/Fe(0.8\ nm)]_8$ sample. The $dMR/d\alpha$ *vs.* $\alpha$ curve displays an overall $180^o$ periodicity but six like-sub-periods at 60° intervals. The data are well

described by the expression: $dM/d\alpha(\phi) = 0.00121\cos(6\phi + 0.9092) - 0.00305\cos(2\phi + 1.59471)$, as denoted by the black dashed line. (f)-(g) $MR_{max}$ (and $MR_{min}$) and corresponding $B_{max}$ (and $B_{min}$) as a function of in-plane angle $\alpha$. The $MR_{max}$ (and $B_{max}$) and $MR_{min}$ (and $B_{min}$) present an irregular $60^{o}$ periodicity, respectively.

## *3.4. **Magnetic force microscopy measurements***

To achieve a deeper understanding of the physical nature of our Fe/FeSn samples, we further investigated their out-of-plane magnetotransport properties. The room-temperature Hall resistivity ($\rho_H$) versus out-of-plane magnetic field ($\rho_H$ *vs.* $B$) curve for $Fe(2.5\ nm)/[FeSn(2\ nm)/Fe(0.8\ nm)]_8$ sample, measured under relatively low magnetic fields, is plotted in Fig. 4(a). The $\rho_H$ *vs.* $B$ curve exhibits an overall linear diagonal variation, while a sharp jump in $\rho_H$ is observed at approximately 0.45 T (see the arrows in Fig. 4(a)). This jump is attributed to the out-of-plane reorientation of Fe magnetic moments, which is corroborated by the saturation magnetic field of ~0.5 T in the $\rho_H$ *vs.* $B$ curve of the Fe (2.5 nm) single-layer (inset of Fig. 4(a)). Correspondingly, two sharp peaks of MR are observed in the MR *vs.* $B$ curve (Fig. 4(b)). Moreover, measurements of $\rho_H$ and MR versus the out-of-plane angle $\beta$ (ranging from $0^{o}$ to $90^{o}$) were performed, and the results are analyzed in Supplementary Fig. S7.

We use real-space MFM to further probe the magnetization reversal of our $Fe(2.5\ nm)/[FeSn(2\ nm)/Fe(0.8\ nm)]_8$ sample. As shown in Fig. 4(c), the initial magnetic state presents a weak, low-contrast signal with roughly equal fractions of yellow and blue distribution, consistent with dominantly in-plane magnetization. Under a weak applied magnetic field (Fig. 4(d)), a fraction of Fe moments cant out of the film plane, and the initial continuous domain pattern dissociates into discrete segmented domains. With further increasing magnetic field, these fragmented segmented domains undergo gradual merging to form extended domain features (Fig. 4(e) and (f)), with the domain configuration ultimately transitioning into a distinct stripe domain pattern (Fig.

4(g)-(i)). The periodic stripe domains, highlighted by the red diagonal arrow in Fig. 4(i), indicate a stable modulated phase with a prominent out-of-plane magnetization component, which is in agreement with the magnetotransport data in Fig. 4(a) and (b).

With increasing the field above 0.5 T (Fig. 4(j)), the periodic domains of the Fe film vanish, signifying disruption of the antiferromagnetic order in FeSn and the emergence of a new dominant magnetic ground state. Under sufficiently strong out-of-plane fields (2 T and 6 T in Fig. 4(k)-(l)), the magnetic moments align uniformly along the out-of-plane direction. Upon field reduction, the intrinsic antiferromagnetic order of the FeSn sublattice recovers first (Fig. 4(n)). Remarkably, further field reduction reveals a prominent memory effect in the ferromagnetic Fe film, as seen by comparing Fig. 4(o)-(q) with Fig. 4(j). This confirms strong exchange coupling between the Fe film and antiferromagnetic FeSn. This interfacial coupling imprints the FeSn spin configuration onto Fe film, stabilizing metastable magnetic domain patterns and providing a promising avenue toward field-tunable magnetic memory and reconfigurable spintronic devices.

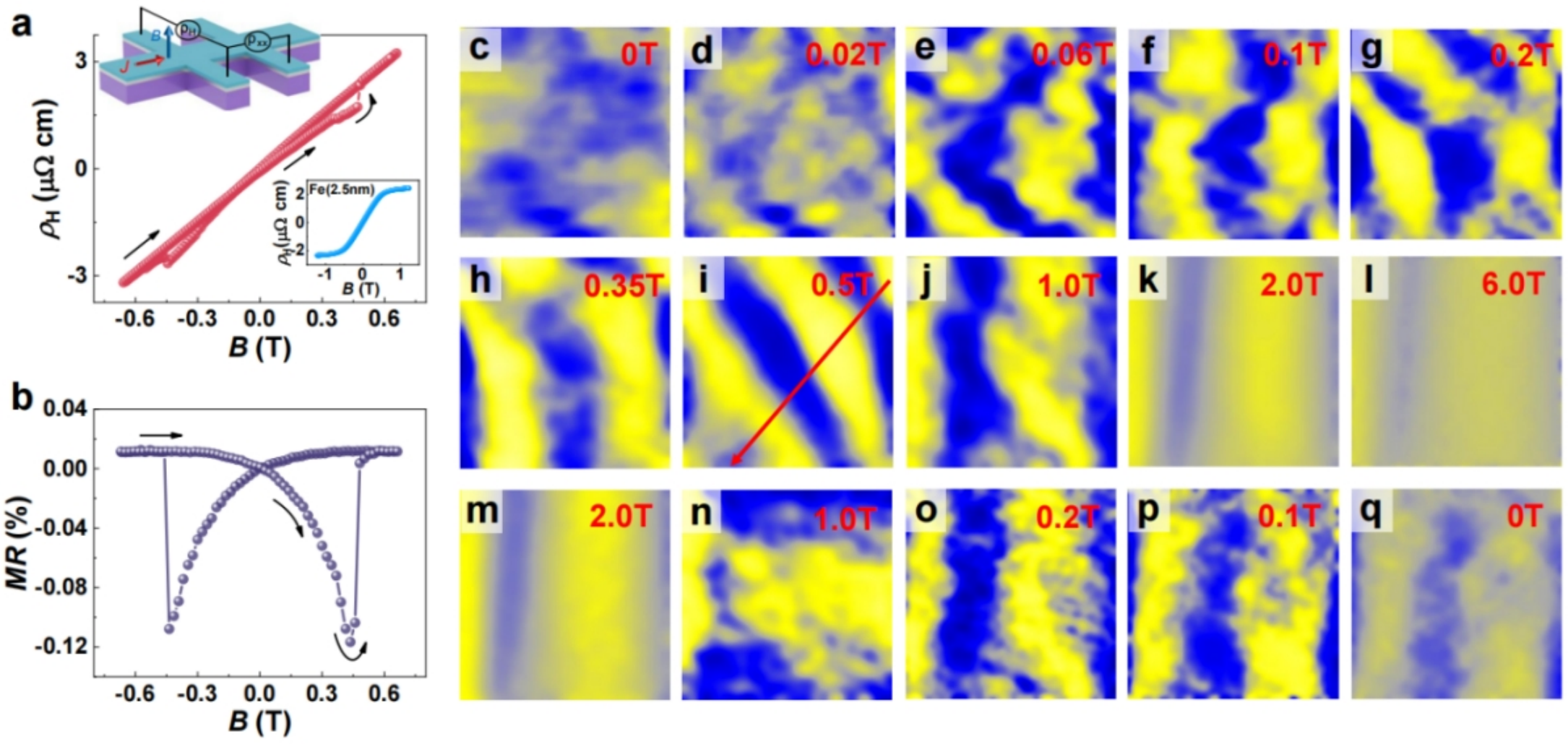

**Fig. 4.** Magnetic force microscopy images. (a) $\rho_H$ *vs.* $B$ curve measured at room temperature for $Fe(2.5 nm)/[FeSn(2 nm)/Fe(0.8 nm)]_8$ sample. Inset: Schematic diagram of MR/$\rho_H$ device measurement (up), and room-temperature $\rho_H$ *vs.* $B$ curve for Fe(2.5 nm) single-layer sample. (b) MR *vs.* $B$ curve for $Fe(2.5 nm)/[FeSn(2 nm)/Fe(0.8 nm)]_8$ sample. Two sharp peaks are observed, which is consistent with the reversal of Fe moments in (a). (c)-(q) MFM images for Fe(2.5 nm)/[FeSn(2

nm)/Fe(0.8 nm)]$_8$ sample measured at 300 K, with the external magnetic field swept from 0 to 6 T and then decreased back to 0. The distinct variation observed in MFM images at ~0.5 T is attributed to the reversal of Fe moments, while the saturated MFM contrast obtained at magnetic fields above 2 T corresponds to the switching of FeSn spins to the out-of-plane orientation.

### *3.5. **Temperature-dependent transport properties***

Based on the aforementioned experiments, we have found quasi-hexagonal Fe can be stabilized by the kagome antiferromagnet FeSn. To gain insight into the role played by FeSn in the Fe/FeSn superlattice samples, we investigated the temperature dependence of the transport properties of Fe(2.5 nm)/[FeSn(2 nm)/Fe(0.8 nm)]$_8$ sample under a high magnetic field up to 9 T. The temperature-dependent longitudinal resistivity ($\rho_{xx}$ *vs.* $T$) curve measured under zero magnetic field displays a metallic characteristic (see Fig. 5(a)). As observed, the $\rho_{xx}$ *vs.* $T$ curve can be divided into two temperature regimes, which are well fitted by distinct equations, respectively: $\rho = \rho_0 + \mathrm{a} \times T$ for 90 K - 300 K, $\rho = \rho_0 + \mathrm{a}_1 \times T + \mathrm{a}_2 \times T^2$ for 2 K - 90 K, as indicated in inset of Fig. 5(a). Three dominant scattering mechanisms including defect scattering, electron-phonon scattering (EPS), and electron-electron scattering (EES) were used to analyze our experimental data [43,44]. In above equations, the $\rho_0$ denotes the temperature-independent residual resistivity arising from defects and surface/interface scattering, $\mathrm{a}_1 \times T$ and $\mathrm{a}_2 \times T^2$ embody the EPS and EES contributions, respectively. Therefore, in the high-temperature regime from 90 K to 300 K, resistivity is dominated by EPS, while the contribution from EES gradually increases below 90 K.

The $\rho_H$ *vs.* $B$ curves measured at temperatures from 2 K to 300 K are summarized in Fig. 5(b). At 9 T, $\rho_H$ rises slightly with increasing temperature, a behavior analogous to that reported for thick FeSn thin films [41,45,46]. Moreover, $\rho_H$ nearly saturates above 2 T, consistent with the MFM results in Fig. 4(k). Accordingly, the MR *vs.* $B$ curves measured over the temperatures range of 2 K to 300 K are plotted in Fig. 5(c). A minor dip in MR at low fields corresponds to the reversal of Fe moments, as indicated in Fig. 4(b). Given that FeSn’s spin moments lie in-plane [39,47], the observed negative MR below the saturation field shows a parabolic-like profile, which is analogous to the MR behavior of CrSBr, a van der Waals antiferromagnet possessing in-plane spin moments [48]. Consequently, it can be concluded that the spin moments of FeSn are oriented in-plane under low magnetic fields, whereas they switch to an out-of-plane orientation above the saturation magnetic field [49,50], as schematically illustrated in the inset of Fig. 5(c). Finally, Fig. 5(d) summarizes the temperature-dependent ordinary Hall coefficient $R_0$, extracted from $\rho_{\mathrm{H}} = R_0B + \rho_{\mathrm{AHE}}$ for $B > 3$ T, together with the carrier density $n$ calculated from $R_0$. The $n$ increases gradually as temperature decreases, yet it displays a slight reduction at 2 K, which is consistent with the signature of strong EES effect.

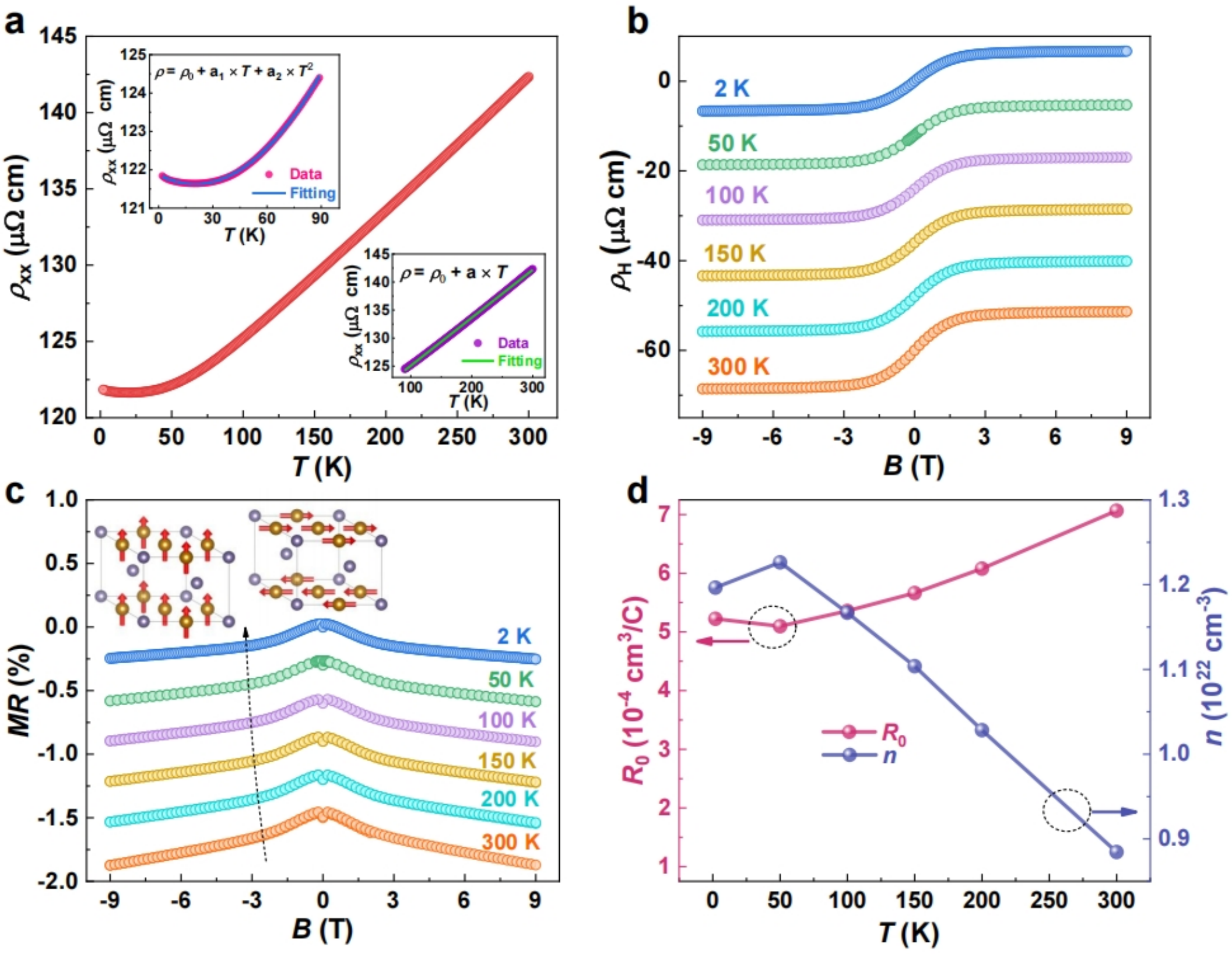

**Fig. 5.** Temperature-dependent transport properties. (a) $\rho_{\mathrm{xx}}$ *vs.* $T$ curve of Fe(2.5 nm)/[FeSn(2 nm)/Fe(0.8 nm)]$_8$ sample under zero magnetic field (2 K - 300 K). Inset: $\rho_{\mathrm{xx}}$ *vs.* $T$ curve was fitted by different equations in two temperature ranges: $\rho = \rho_0 + \mathrm{a}_1 \times T + \mathrm{a}_2 \times T^2$ for 2 K - 90 K (upper left), $\rho = \rho_0 + \mathrm{a} \times T$ for 90 K - 300 K (lower right). The EPS plays a dominant role in the high-temperature range of 90 K to 300 K, while the contribution of EES gradually increases as the temperature decreases below 90 K. (b)-(c) $\rho_H$ *vs.* $B$ curves and MR *vs.* $B$ curves of $Fe(2.5\ nm)/[FeSn(2\ nm)/Fe(0.8\ nm)]_8$ sample measured at 2 K, 50 K, 100 K, 150 K, 200 K and 300 K. (d) The ordinary Hall coefficient $R_0$ and corresponding carrier density $n$ as a function of temperature. The $n$ gradually reduces with rising temperature, whereas a slight reduction at the very low temperature of 2 K is consistent with the signature of strong EES effect.

## 4. Conclusions

In summary, the stabilization of quasi-hexagonal Fe can be realized by incorporating kagome antiferromagnetic FeSn into Fe/FeSn superlattices, which was facilitated by the combined effects of favorable lattice matching and strong interfacial exchange coupling across Fe/FeSn interfaces. Correspondingly, the Fe/FeSn superlattices show an in-plane magnetic easy axis, with a well-defined 60° periodicity in magnetic properties but an irregular 60° periodicity in magnetotransport properties due to the distinct magnetic anisotropies of the $[FeSn(2\ nm)/Fe(0.8\ nm)]_8$ superlattice and the 2.5 nm-thick Fe single layer. The out-of-plane magnetic reversal characteristics were further characterized by MFM measurements, which confirms a strong exchange coupling interaction between the ferromagnetic Fe film and the antiferromagnetic FeSn layer at their interfaces. By imprinting the spin configuration of the FeSn sublattice onto the Fe film, this interfacial coupling effect stabilizes metastable magnetic domain patterns. Meanwhile, high-field temperature-dependent transport measurements also elucidate the role of FeSn in modulating the magnetic behavior of the Fe/FeSn superlattices. The Fe/FeSn superlattice formation facilitates the realization of high-quality quasi-hexagonal Fe, resolving the long-standing challenge of preparing phase-pure hexagonal Fe by conventional thin-film deposition approaches. Our work not only deepens the fundamental understanding of the physical properties of quasi-hexagonal Fe, but also establishes a viable strategy for stabilizing quasi-hexagonal phases in non-hexagonal materials and systematically characterizing their physical behaviors, which in turn lays a solid foundation for the discovery of novel phenomena in kagome materials.

# Acknowledgments

This work was supported by the National Key R&D Program of China (grant no. 2022YFA1405100), the National Natural Science foundation of China (Grant No.s 12374125, 12241405, 12427805, 12474124, 12527803, 51627901, 12527803, 51627901), the NSAF (Grant No. U2330129), the Chinese Academy of Sciences Project for Young Scientists in Basic Research (Grant No. YSBR-084).